\documentclass[
superscriptaddress, 
amsmath,
amssymb,
aps, 
physrev,
twocolumn, 
showkeys,  
nofootinbib,   
]{revtex4-2}

\usepackage{graphicx}
\usepackage{dcolumn}
\usepackage{bm}
\usepackage[colorlinks=true, citecolor=blue, linkcolor=blue, urlcolor=blue]{hyperref}

\usepackage{multirow}

\begin{document}

\preprint{APS/123-QED}

\title{\textbf{Reducing master-clock phase-noise infidelity in quantum processors with a room-temperature sapphire oscillator}}

\author{P.S. Borisov}
\email{borisov.ps@phystech.edu}
\affiliation{Moscow Institute of Physics and Technology, 9 Instituskiy Pereulok, Dolgoprudny, Moscow Region 141701, Russia}
\affiliation{JSC Molecular Electronics Research Institute, 6-1 Akademika Valieva Street, Zelenograd, Moscow 124460, Russia}
\affiliation{Institute of Microelectronics Technology and High Purity Materials of RAS, 6 Academician Osipyan Street, Chernogolovka, Moscow Region 124432, Russia}

\author{A.R. Safin}
\affiliation{Moscow Institute of Physics and Technology, 9 Instituskiy Pereulok, Dolgoprudny, Moscow Region 141701, Russia}
\affiliation{Kotel’nikov Institute of Radio-Engineering and Electronics of RAS, 11-7 Mokhovaya Street, Moscow 125009, Russia}
\affiliation{Moscow Power Engineering Institute, 14 Krasnokazarmennaya Street, Moscow 111250, Russia\vspace*{1em}}

\date{\today}

\begin{abstract}
The phase noise of the master clock, which sets the time base for all control signals, directly induces qubit dephasing and degrades gate fidelity in quantum processors. In this paper, we use the filter-function formalism to quantify master-clock-induced process infidelities across microwave-controlled qubit platforms. 
By combining single-sideband phase-noise spectra at a $10~\mathrm{GHz}$ carrier with first-order longitudinal filter functions for five standard control protocols, we evaluate a room-temperature sapphire-loaded cavity oscillator (SLCO) in both free-running and interferometrically stabilized configurations against a commercial synthesizer. While commercial synthesizers are limited by broad phase-locked-loop noise pedestals at microsecond and millisecond timescales, the room-temperature SLCO achieves a $-163~\mathrm{dBc/Hz}$ broadband white phase-noise floor and suppresses close-to-carrier $1/f^3$ fluctuations by over $20~\mathrm{dB}$ under interferometric stabilization. As a result, the SLCO reduces single-qubit gate infidelities by two to four orders of magnitude, maintaining errors at the $10^{-9}\text{--}10^{-7}$ level from $50~\mathrm{ns}$ superconducting gates to $100~\mathrm{ms}$ atomic sequences. This performance effectively removes master-clock phase noise from the qubit error budget without requiring cryogenic oscillator infrastructure.

\end{abstract}

\maketitle

\section{Introduction}

Since the pioneering proposals of the 1980s \cite{Feynman1982, Deutsch1985}, quantum computing has progressed from theoretical concepts into experimental devices capable of outperforming classical computers on specific tasks. This progress is motivated by a range of applications \cite{Acin2018}, from the efficient simulation of quantum many-body systems that are intractable for classical machines to the principled speedup that quantum algorithms \cite{Montanaro2016} offer for problems such as integer factoring and unstructured search. These goals have driven the development of multiple physical platforms \cite{Vuksic2026, Turyshev2026}, including superconducting circuits, trapped ions, neutral atoms, photonic schemes, semiconductor spin qubits, and nitrogen-vacancy centers in diamond. Moving from laboratory demonstrations to scalable processors, however, requires both increasing the qubit count and preserving gate accuracy as the system grows --- a dual requirement already embedded in the DiVincenzo criteria \cite{DiVincenzo2000}. 

Maintaining high fidelity depends on identifying and suppressing noise sources that degrade gate operations, a challenge that grows with system size. Efforts to extend qubit coherence have traditionally concentrated on reducing decoherence through better qubit design, improved materials, and isolation from the environment \cite{Brown2021, Krasnok2024}. As a result, dephasing times in many qubit technologies now extend to milliseconds or seconds, depending on the modality, and operational fidelities have reached $\sim99.9\%$ and even more \cite{Poletto2026, Ransford2026}. One of the main decoherence sources is dephasing, which degrades the relative phase between quantum basis states and is usually driven by noise in the qubit bias or control fields. As intrinsic qubit coherence improves, however, imperfections in the classical electronic controllers (whether static, dynamic, systematic, or random) increasingly limit the performance of the whole processor \cite{Dijk2019}.

In particular, phase noise from the master clock (the primary frequency reference for the control electronics) directly causes qubit dephasing. Ball~\textit{et al.} \cite{Ball2016} linked oscillator phase-noise metrics to dephasing spectral densities and calculated fidelity bounds for trapped-ion and superconducting qubits, showing that the master clock sets a limit outside the cryogenic environment. Microwave-controlled platforms such as trapped ions and superconducting circuits require a local oscillator (LO) for upconversion to gigahertz frequencies \cite{Day2022, Brito2025}. The LO introduces a static frequency offset, which can be removed by locking the LO to a stable reference, and phase noise, which can only be suppressed within the loop bandwidth. An Integer-$N$ synthesizer with a phase-locked loop (PLL) removes the static offset and attenuates in-band phase noise, yet out-of-band noise remains. Jaeger~\textit{et al.} \cite{Jaeger2026} implemented such a synthesizer and calculated a $\pi$-gate fidelity above $99.943\%$ from measured phase-noise data, identifying phase noise as the dominant source of infidelity because it cannot be calibrated out. 

This leaves open which spectral components dominate the loss. Ball~\textit{et al.} had emphasized the role of high-frequency components, but Barsotti~\textit{et al.} \cite{Barsotti2026} showed that this conclusion rests on an incorrect conversion between phase-noise and frequency-noise spectral densities. Their simulations show that the dominant contributions come from components near the Rabi frequency and, for realistic spectra, from low-offset components that grow in importance for longer sequences; far-from-carrier components contribute only marginally.

In this work, we evaluate a room-temperature sapphire-loaded cavity oscillator (SLCO) as an ultralow-noise master clock for microwave-controlled quantum platforms. Using the filter-function formalism and measured $10~\mathrm{GHz}$ single-sideband phase-noise spectra, we compare single-qubit gate infidelities across five representative control protocols for both free-running and interferometrically stabilized SLCO configurations against a commercial synthesizer. This analysis identifies the spectral regions contributing most strongly to gate errors at different gate durations and demonstrates that, owing to the ultralow phase noise of the SLCO across the entire offset spectrum, process infidelity is reduced by several orders of magnitude without requiring cryogenic oscillator infrastructure.

\section{From the reference oscillator to the qubit drive}

\begin{figure*}
\includegraphics[width=0.8\textwidth]{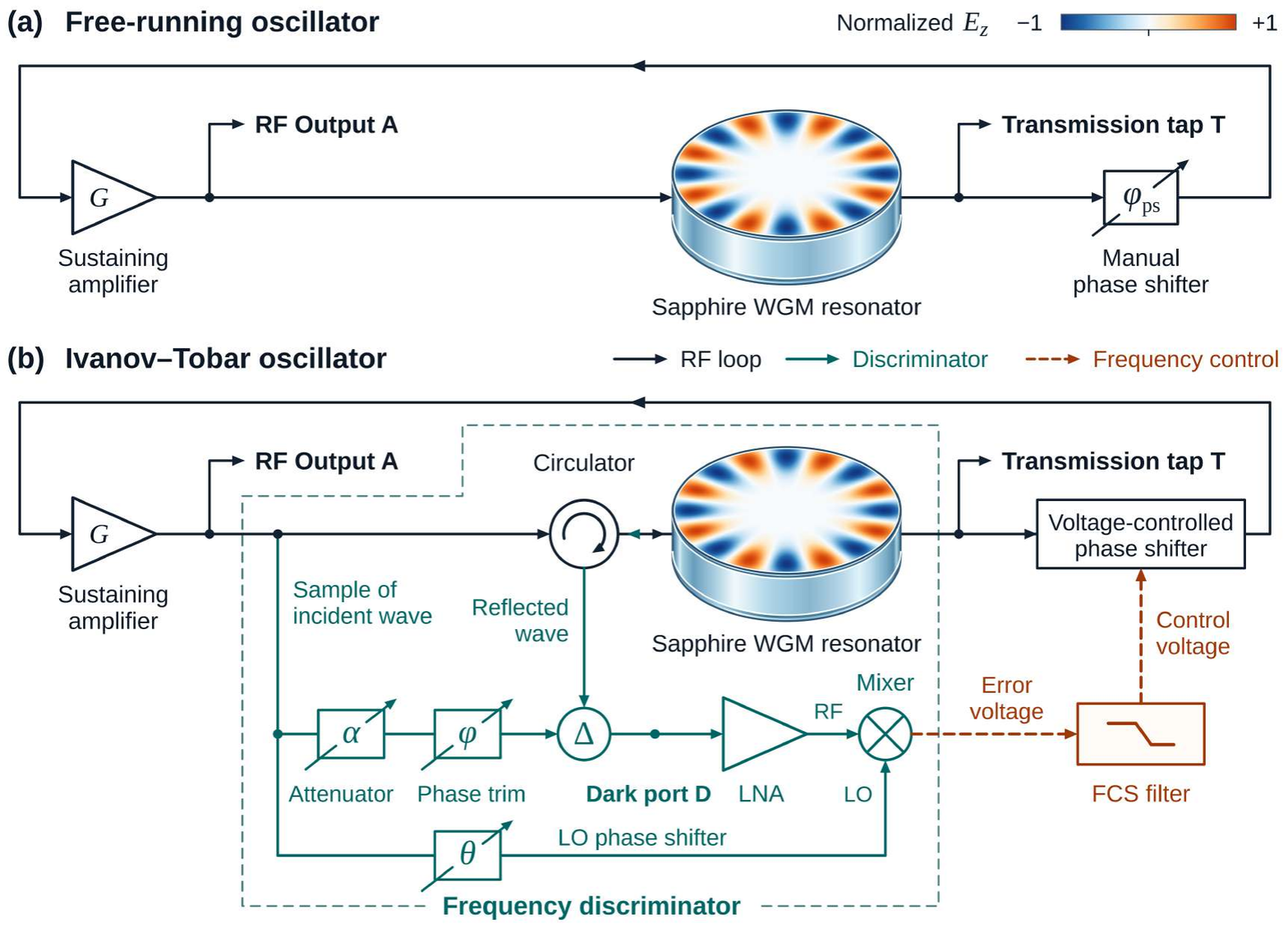}
\caption{\label{fig:scheme}Room-temperature sapphire-loaded cavity oscillators. (a) Free-running oscillator. (b) Ivanov--Tobar oscillator with an interferometric frequency discriminator (dashed outline). Ports A and T sample the radio-frequency (RF) outputs of the amplifier and resonator, respectively. The cutaways show the axial electric field $E_z$ in the disk midplane, normalized to its peak magnitude.}
\end{figure*}

A room-temperature sapphire-loaded cavity oscillator (SLCO) can serve as a microwave reference for qubit control. Figure~\ref{fig:scheme} compares the conventional feedback loop with the interferometrically stabilized Ivanov--Tobar architecture \cite{Ivanov1996, Ivanov1998, Ivanov2006}. In the free-running configuration shown in Fig.~\ref{fig:scheme}(a), the oscillation frequency is determined by the transmission resonance of a high-$Q$ whispering-gallery mode (WGM) of the sapphire disk. The transmitted signal is fed back to the input of the sustaining amplifier through a manually adjustable phase shifter. The phase shift $\varphi_{\mathrm{ps}}$ is chosen such that the total phase accumulated around the loop is an integer multiple of $2\pi$ at resonance, while the saturated amplifier gain $G$ compensates for the insertion losses of the resonator and the remaining loop components. The microwave signal can be extracted either at the amplifier output (port A) or at the resonator output (port T), where the resonator provides additional filtering of the amplifier noise. 

In the Ivanov--Tobar configuration [Fig.~\ref{fig:scheme}(b)], the sapphire resonator serves both as the frequency-selective element of the oscillator loop and as the dispersive element of an interferometric frequency discriminator \cite{Ivanov1996, Ivanov1998, Ivanov2006}. A circulator directs the reflected wave to a difference combiner $\Delta$, where it interferes with a coherent fraction of the incident wave. The attenuation $\alpha$ and phase shift $\varphi$ in the reference arm are adjusted to achieve destructive interference at the dark port D on resonance. This arrangement suppresses the carrier while retaining the sidebands associated with oscillator frequency fluctuations. The residual signal is amplified by a low-noise amplifier (LNA) and applied to the RF input of a mixer. A second fraction of the incident signal drives the local oscillator (LO) input through an adjustable phase shifter. The phase $\theta$ is set to maximize the sensitivity of the mixer output voltage to frequency detuning. The resulting error voltage is filtered by the loop filter of the frequency control system (FCS) and applied to the voltage-controlled phase shifter in the oscillator loop. The negative feedback thus established suppresses frequency fluctuations originating in the sustaining amplifier within the control bandwidth. In both configurations, a frequency divider can derive a distribution clock at tens to hundreds of megahertz from the microwave output. Subsequent synthesis sets the carrier at the qubit. 

The control frequency depends on the physical
transition and the control methods of each qubit platform. Table~\ref{tab:table1} summarizes the frequencies employed across representative implementations \cite{Ransford2026, Nielsen2010, Krantz2019, Loschnauer2025, AbuGhanem2025, Bruzewicz2019}. As shown in Table~\ref{tab:table1}, the target control frequencies across commercial platforms cluster in the 1--20 GHz microwave range. A microwave field can directly drive transitions in superconducting transmons (4.0--6.5 GHz), silicon spin qubits (11--20 GHz), and NV centers (2.87 GHz). Similarly, neutral-atom processors (6.83 GHz for $^{87}\mathrm{Rb}$) and integrated photonic platforms (1--10 GHz for electro-optic modulators) require phase-coherent microwave synthesis derived from a common master reference clock.

\begin{table}[h]
\caption{\label{tab:table1}
Representative qubit platforms and their control frequencies used in commercial implementations.}
\begin{ruledtabular}
\renewcommand{\arraystretch}{1.5}
\begin{tabular}{ccc}
Platform & Qubit type & Control freq. \\ 
\hline 

Google (Sycamore/Willow) & Transmon & 4.5--6.5 GHz  \\
OQC (Toshiko) & Transmon & 4.2--4.6 GHz  \\
IBM (Eagle/Heron/Condor) & Transmon & 4.5--5.7 GHz  \\

Rigetti (Aspen/Ankaa) & Transmon & 4.0--5.5 GHz  \\

Diraq (SiMOS) & Silicon spin & 13--20 GHz  \\
Intel (Tunnel Falls) & Silicon spin & 11--20 GHz  \\

Quantum Brilliance & NV-center & 2.87 GHz  \\  

Quantinuum (Helios) & Trapped ion & 8.04 GHz\footnotemark[1]  \\
IonQ (Forte) & Trapped ion & 12.64 GHz\footnotemark[1] \\
Oxford Ionics (QUARTET) & Trapped ion & 0.24/3.23 GHz\footnotemark[1]   \\

QuEra (Aquila/Gemini) & Neutral atom & 6.83 GHz\footnotemark[2] \\
PASQAL (Orion) & Neutral atom & 6.83 GHz\footnotemark[2] \\ 

Xanadu (Borealis/Aurora) & Photonic & 1--10 GHz\footnotemark[3] \\
PsiQuantum (Omega) & Photonic & 1--10 GHz\footnotemark[3] \\

\end{tabular}
\end{ruledtabular}
\footnotetext[1]{Both laser-driven Raman gates (Quantinuum and IonQ) and laser-free microwave/RF electronic control (Oxford Ionics) are used in trapped-ion platforms.}
\footnotetext[2]{The ground-state hyperfine splitting of $^{87}\mathrm{Rb}$ (Raman/MW control). Analog Rydberg experiments also use optical drives with Rabi frequencies up to 2--2.5~MHz.}
\footnotetext[3]{The electronic frequency band refers to electro-optic modulation of telecom-band optical pulses near 1550 nm.}
\end{table}

For trapped-ion platforms such as IonQ and Quantinuum, current commercial systems rely on laser-driven Raman gates, where microwave signals drive the optical modulators. However, laser-free microwave- and RF-driven electronic control of trapped ions is both an active research direction \cite{Bruzewicz2019} and already deployed in commercial systems such as those from Oxford Ionics \cite{Loschnauer2025}, which fit directly into the master-clock framework discussed here. The narrow trapped-ion hyperfine carrier frequencies at $\sim 8.04$~GHz, $\sim 12.64$~GHz, and $\sim 3.23$~GHz correspond to $^{137}\mathrm{Ba}^{+}$, $^{171}\mathrm{Yb}^{+}$, and $^{43}\mathrm{Ca}^{+}$, respectively.

Across microwave-driven platforms~\cite{Bardin2020, Bardin2021}, an SLCO is well suited as a master reference source. Because of its high quality factor, the SLCO directly generates an ultralow-phase-noise microwave signal~\cite{Ivanov1996, Ivanov2006} in the gigahertz range, delivering a stable reference near $10$~GHz after a low-noise amplification stage. From this carrier, frequency division, mixing, or low-order multiplication provides access to the relevant qubit control bands, with the resulting phase noise determined by the frequency scaling ratio and the residual noise of those synthesis stages. In contrast, synthesizing a gigahertz carrier by multiplying a low-frequency megahertz quartz reference by a factor $N$ degrades the phase noise by at least $20\log_{10} N$ dB (e.g., a 40 dB penalty when scaling from 100 MHz to 10 GHz) even for an ideal noiseless multiplier, on top of residual synthesis noise \cite{Sullivan1990, Jaeger2026}. By avoiding this high-order multiplication penalty, the SLCO architecture preserves high gate fidelities across large-scale processors. For example, deriving a microwave synthesis chain from a cryogenic sapphire oscillator (CSO) has already been shown to yield an $8.7$~s coherence time in a $^{171}\mathrm{Yb}^{+}$ trapped-ion processor, confirming that the phase noise of the master reference directly impacts gate fidelities \cite{Tan2023}; a room-temperature SLCO brings these architectural benefits to scalable processors without cryogenic overhead.

\section{Phase noise in sapphire oscillators}

The output of a real oscillator can be written as
\begin{equation}
V(t) = [V_0 + \delta V(t)]\cos[2 \pi f_0 t + \phi_0 + \delta \phi(t)] + V_{\mathrm{add}}(t),
\label{eq:oscillator-signal}
\end{equation}
where $V_0$, $\phi_0$, and $f_0$ are the nominal amplitude, phase, and carrier frequency; $\delta V(t)$ and $\delta\phi(t)$ represent amplitude and phase fluctuations; $V_{\mathrm{add}}(t)$ is the additive noise component. In the spectral domain near the carrier, the noise separates into amplitude-modulation (AM) and phase-modulation (PM) components, with the PM component dominating close to the carrier for low-noise oscillators. The additive term $V_{\mathrm{add}}(t)$ is present even in the absence of the carrier and sets a flat white-noise floor at large offsets.

The magnetic field experienced by the qubit is proportional to the oscillator output, $B(t)=\kappa V(t)$ (or $E(t)=\kappa V(t)$ for electric-field-driven qubits), where $\kappa$ is an effective transfer coefficient determined by the coupling geometry and the impedance of the system. Consequently, the noise of the oscillator is transferred to the fields that drive the qubit  \cite{Dijk2019}. If $\kappa$ is assumed constant over the relevant bandwidth, the spectral composition of the noise remains unchanged: $\kappa$ only sets the overall scale and does not alter the shape of the spectrum.

The low phase noise of sapphire-based oscillators originates from the high quality factor of sapphire whispering-gallery-mode (WGM) resonators~\cite{McNeilage2004, Kensbock2025}. At room temperature, unloaded quality factors $Q_0 > 10^5$ are routinely achieved in the microwave range, where dielectric loss in sapphire remains the dominant loss mechanism \cite{Krupka1999, Iltchenko2024}. Here, $Q_0$ is governed by two primary factors: the operating temperature, which sets the intrinsic dielectric loss tangent of sapphire, and the crystal geometry, which confines the electromagnetic field and suppresses radiative and metallic-wall losses \cite{Cuthbertson1998, Hartnett2013}. In particular, $Q_0$ can be maximized by optimizing the disk diameter $D$ and height $h$. Once the resonator geometry is fixed, coupling at the microwave ports sets the loaded quality factor $Q_{l}$ and hence the resonator linewidth seen by the sustaining amplifier.

In the conventional loop [Fig.~\ref{fig:scheme}(a)], steady-state oscillation satisfies the Barkhausen amplitude and phase conditions \cite{Rubiola2008}: $|G S_{21}| = 1$ and
\begin{equation}
\arg G + \arg S_{21} + \varphi_{\mathrm{ps}} = 2\pi n,
\label{eq:phase-balance}
\end{equation}
where $\arg G$ is the phase shift of the sustaining amplifier and loop electronics, $\arg S_{21}$ is the transmission phase of the resonator, and $n$ is an integer. In this configuration, the sustaining amplifier is the primary noise source, and the resonator shapes the amplifier phase fluctuations into the output spectrum via the Leeson model \cite{Rubiola2008, Leeson1966}. Within this model, the single-sided phase-noise power spectral density (PSD) at the amplifier output (port A) is given by
\begin{equation}
    S_{\phi}^{(1)}(f) = \frac{Fk_BT}{P_s} \left[ 1+ \left ( \frac{f_0}{2Q_l f} \right)^2  \right] \left( 1+ \frac{f_c}{f}  \right),
\label{eq:leeson}
\end{equation}
where $S_{\phi}^{(1)}(f)$ is expressed in $\mathrm{rad}^2/\mathrm{Hz}$ and includes contributions from both sidebands, $f_0$ is the carrier frequency, $Q_l$ is the loaded quality factor, $f$ is the offset frequency from the carrier, $f_c$ is the $1/f$ corner frequency, $F$ is the noise factor of the sustaining amplifier, $k_B$ is the Boltzmann constant, $T$ is the absolute temperature of the amplifier, and $P_s$ is the available power at the amplifier input. Following standard metrological convention \cite{Ball2016}, oscillator performance is commonly quoted in terms of the single-sideband (SSB) phase noise in $\mathrm{dBc}/\mathrm{Hz}$:
\begin{equation}
    \mathcal{L}(f) = 10\log_{10}\left[\frac{1}{2}S_\phi^{(1)}(f)\right].
\label{eq:SSB}
\end{equation}
Below the Leeson frequency $f_L=f_0/(2Q_l)$, the $(f_0/2Q_lf)^2$ term dominates, so the near-carrier noise scales as $1/Q_l^2$. Thus, increasing the loaded $Q_l$ directly lowers the near-carrier phase noise, while the factor $(1+f_c/f)$ accounts for the flicker-noise contribution at small offsets.

When the interferometric frequency discriminator is introduced [Fig.~\ref{fig:scheme}(b)], carrier cancellation at the dark port D places the LNA and mixer in the small-signal regime, suppressing flicker phase noise in the discriminator readout \cite{Ivanov1996, Ivanov2006}. Feedback from the demodulated error signal then suppresses the sustaining-amplifier noise, leaving the oscillator limited by thermal and dielectric fluctuations of the resonator frequency and the residual readout noise:
\begin{equation}
S_\phi^{(1)}(f) = S_\phi^{\mathrm{res}}(f) + S_\phi^{\mathrm{FD}}(f),
\label{eq:ivanov-tobar}
\end{equation}
where $S_\phi^{\mathrm{res}}(f)$ describes the phase noise due to intrinsic fluctuations of the resonator frequency, and $S_\phi^{\mathrm{FD}}(f)$ represents the noise contribution of the interferometric frequency-discriminator readout. Even in the limit of perfect carrier suppression at the dark port, this readout remains bounded by a fundamental thermal noise floor set by the resonator and the LNA, which cannot be eliminated by carrier suppression alone \cite{Ivanov1998}.

\begin{figure}[h]
\includegraphics[width=\columnwidth]{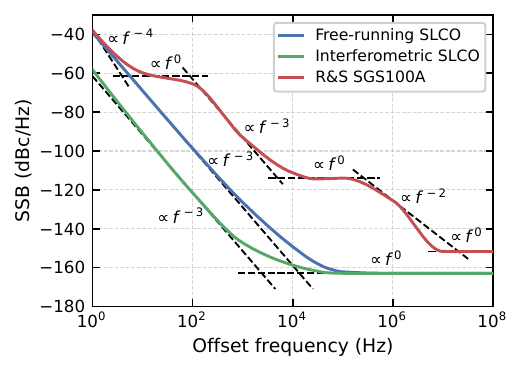}
\caption{\label{fig:phase_noise_comparison}Single-sideband (SSB) phase noise $\mathcal{L}(f)$ at a $10$ GHz carrier versus offset frequency $f$ for the free-running SLCO, the interferometrically stabilized SLCO \cite{Ivanov1998, Ivanov2006}, and a commercial R\&S SGS100A synthesizer \cite{RS2026}. Black dashed lines indicate power-law asymptotes ($\propto f^{p}$ with $p = -4, -3, -2, 0$) characterizing distinct noise regimes. Interferometric stabilization suppresses close-to-carrier flicker noise by over $20$~dB below $1$~kHz, while both SLCO configurations converge to a common $-163$~dBc/Hz white phase-noise floor above $1$~MHz.}
\end{figure}

Figure~\ref{fig:phase_noise_comparison} compares the single-sideband (SSB) phase-noise spectra $\mathcal{L}(f)$ [Eq.~\eqref{eq:SSB}] at a $10$ GHz carrier for three microwave sources: the free-running SLCO, the same oscillator stabilized by an interferometric frequency discriminator, and a commercial microwave synthesizer. As a representative example of synthesizers commonly used in qubit control setups, we take a Rohde \& Schwarz SGS100A \cite{RS2026}. Over different offset ranges, these spectra exhibit characteristic power-law segments $\mathcal{L}(f) \propto f^{p}$ corresponding to distinct noise processes: random-walk frequency noise ($p = -4$), flicker frequency noise ($p = -3$), white frequency noise ($p = -2$), flicker phase noise ($p = -1$), and white phase noise ($p = 0$) \cite{Ball2016, Rutman1978}.

In accordance with the Leeson model [Eq.~\eqref{eq:leeson}], the free-running SLCO displays a steep $\propto f^{-3}$ flicker-frequency slope at low offsets due to unsuppressed sustaining-amplifier fluctuations, rolling off near the Leeson frequency $f_L = f_0/(2Q_l)$ in the tens-of-kilohertz range before settling onto a white phase-noise floor $(p = 0)$ of $-163$ dBc/Hz above 1 MHz. Introducing the interferometric discriminator suppresses this close-to-carrier flicker noise by more than 20 dB below 1 kHz, consistent with Eq.~\eqref{eq:ivanov-tobar}, where the amplifier noise is replaced by the lower resonator and discriminator limits. This reduces $\mathcal{L}(f)$ to approximately $-122$ dBc/Hz at 100 Hz and $-147$ dBc/Hz at 1 kHz, while converging to the same $-163$ dBc/Hz white-noise floor beyond the bandwidth ($f \gtrsim 1$ MHz). 

By contrast, commercial microwave synthesizers exhibit a considerably higher phase-noise PSD, characterized by a multi-stage profile caused by nested phase-locked loops. For the R\&S SGS100A synthesizer, steep close-to-carrier random-walk frequency noise ($\propto f^{-4}$) below 5 Hz transitions into a plateau of approximately $-60$ dBc/Hz between 5 and 100 Hz, reflecting the bandwidth of the inner reference-locking loop. From 100 Hz to 3 kHz, the spectrum follows a $\propto f^{-3}$ flicker-frequency slope governed by the multiplied noise of the internal reference, before flattening into a second, broad plateau around $-114$ dBc/Hz 
across 10 to 300 kHz within the bandwidth of the main phase-locked loop. Above this loop bandwidth ($f \gtrsim 300$~kHz), the feedback loop no longer suppresses voltage-controlled oscillator (VCO) fluctuations, and the spectrum transitions to the characteristic $\propto f^{-2}$ decay of the unlocked VCO before flattening onto a broadband white phase-noise floor of approximately $-152$ dBc/Hz above 10 MHz. Consequently, both SLCO configurations outperform the commercial synthesizer across the entire measured spectrum.

Overall, room-temperature SLCOs combine high WGM quality factors with interferometric carrier suppression to achieve an ultralow phase-noise PSD that outperforms commercial microwave synthesizers across the entire relevant offset spectrum without requiring cryogenic infrastructure \cite{Ivanov1998, Ivanov2006}.  In the following section, we quantify how these spectral differences translate into single-qubit gate infidelities using the filter-function formalism.

\section{Filter-function formalism of single-qubit control}

The dynamics of a qubit under a control field $\vec{h}(t)$ in the presence of stochastic noise $\delta \vec{h}(t)$ can be described by the total Hamiltonian \cite{Hangleiter2021, Green2013} as
\begin{equation}
\hat{H}(t) = \hat{H}_c(t) + \hat{H}_n(t).
\label{eq:hamiltonian}
\end{equation}
Here $\hat{H}_c(t)$ is the control Hamiltonian, implemented by the experimentalist to generate the desired control operation during the time interval $t\in [0,\tau]$ (where $\tau$ is the total duration of the operation), and $\hat{H}_n(t)$ is the noise Hamiltonian, which captures classical fluctuations arising from both the local environment and imperfections in the control drive. Written in the three-dimensional Pauli basis, these two terms take the form $\hat{H}_c(t) = \vec{h}(t)\cdot\hat{\vec{\sigma}}$ and $\hat{H}_n(t) = \delta\vec{h}(t)\cdot\hat{\vec{\sigma}}$. Here and throughout, we set $\hbar=1$, so that the components of $\vec{h}(t)$ and $\delta \vec{h}(t)$ have units of angular frequency.

In many physical platforms relevant to quantum information processing, the dephasing time $T_2$ is considerably shorter than the energy-relaxation time $T_1 \gg T_2$, and the two processes are governed by distinct physical mechanisms. Consequently, fidelity is degraded by dephasing before amplitude relaxation becomes significant. The transverse noise components $\delta h_x(t)$ and $\delta h_y(t)$, which induce transitions between the computational states and thus contribute to amplitude damping, can therefore be neglected to first approximation \cite{Green2013}. Accordingly, we consider a model in which the noise vector $\delta \vec{h}(t)$ has only a $z$-component, so that the noise Hamiltonian $\hat{H}_n(t)$ reduces to $\delta h_z(t) \hat{\sigma}_z$ and captures only the dephasing contribution.

For longitudinal noise, the expected process fidelity to first order can be written as 
\begin{equation}
    \mathcal{F}(\tau) \approx \frac{1}{2} \{1+e^{- \chi(\tau)}\},
\label{eq:fidelity}
\end{equation}
where $\chi(\tau)$ is the error integral \cite{Green2012, Green2013}. In the filter-function formalism, $\chi(\tau)$ is expressed as the overlap integral of the single-sided power spectral density $S_z^{(1)}(\omega)$ of the dephasing field $\delta h_z(t)$ and the dimensionless filter function $F_z^{(1)}(\omega\tau)$ of the control sequence \cite{Ball2016, Green2013}:
\begin{equation}
    \chi(\tau)= \frac{1}{\pi} \int_0^{\infty} S_z^{(1)}(\omega) F_z^{(1)}(\omega\tau) \,\frac{\mathrm{d} \omega}{\omega^2}. 
\label{eq:chi}
\end{equation}
Here $F_z^{(1)}(\omega \tau) =\sum_{i=x,y,z} |R_{zi}(\omega \tau)|^2$ is the first-order dephasing filter function, given by the squared modulus of the frequency-domain control vector and capturing the action of the control Hamiltonian $\hat{H}_c(t)$. The sum over $i=x,y,z$ runs over the three axes of control rotation. Although the noise is restricted to the $z$-axis, the control can rotate the qubit about any of the three axes, and each rotation axis contributes to how the $z$-noise is converted into gate decoherence.

The analytical form of $F_z^{(1)}(\omega\tau)$ depends on the specific operation performed on the qubit. To evaluate the impact of oscillator phase noise across different operational regimes, we consider five representative control protocols: free induction decay (FID) as a worst-case baseline sensitive to low-frequency drift; standard single-qubit rotations ($X_{\pi}$ and $X_{\pi/2}$ gates) of finite duration; and dynamical decoupling sequences, specifically the Hahn spin echo (SE) and CPMG protocols, which suppress low-frequency noise components. The analytical expressions for $F_z^{(1)}(\omega\tau)$ corresponding to these five protocols are summarized in Table~\ref{tab:filter_functions} \cite{Cywinski2008,Green2012, Green2013, Huang2025}. 

\begin{table*}
\caption{\label{tab:filter_functions}
The expressions for the filter functions $F_z^{(1)}(\omega \tau)$ for various quantum gates and sequences of total duration $\tau$.}
\begin{ruledtabular}
\renewcommand{\arraystretch}{2.5}
\begin{tabular}{lll}
Operation / Sequence
 & Control Description & Filter Function  \\
\hline

Free evolution (FID) & $\hat{H}_c=0$ for duration $\tau$ & $4 \sin^2 \left(\dfrac{\omega\tau}{2}\right)$  \\ 

Finite $\pi$-gate ($X_\pi$) & Constant drive $\hat{H}_c=\dfrac{\Omega}{2}\hat{\sigma}_x$, $\Omega=\pi/\tau$ & $\dfrac{4\omega^2(\omega^2+\Omega^2)}{(\omega^2 - \Omega^2)^2}  \cos^2\left(\dfrac{\omega\tau}{2}\right) $ 
\\

Finite $\pi/2$-gate ($X_{\pi/2}$) & Constant drive $\hat{H}_c=\dfrac{\Omega}{2}\hat{\sigma}_x$, $\Omega = \pi/(2\tau)$ & $\dfrac{2\omega^2}{(\omega^2 - \Omega^2)^2}  \left[\omega^2+\Omega^2 - 2 \Omega \omega \sin(\omega 
\tau) \right] $
\\

Hahn spin echo (SE) & Single $\delta$-shaped $\pi$-pulse at $t_1 = \tau/2$  & $16 \sin^4\left(\dfrac{\omega\tau}{4}\right)$  \\ 

CPMG & $n$ $\delta$-shaped $\pi$-pulses at $t_k = \dfrac{k - 1/2}{n}\tau$ & $\begin{cases} 
16 \dfrac{\sin^4(\omega \tau/4n)}{\cos^2(\omega \tau/2n)} \sin^2(\omega \tau/2), \quad \text{even } n \\
16 \dfrac{\sin^4(\omega \tau/4n)}{\cos^2(\omega \tau/2n)} \cos^2(\omega \tau/2), \quad \text{odd } n 
\end{cases}$   \\ 

\end{tabular}
\end{ruledtabular}
\end{table*}

\begin{figure}[h]
    \centering
    \includegraphics[width=\columnwidth]{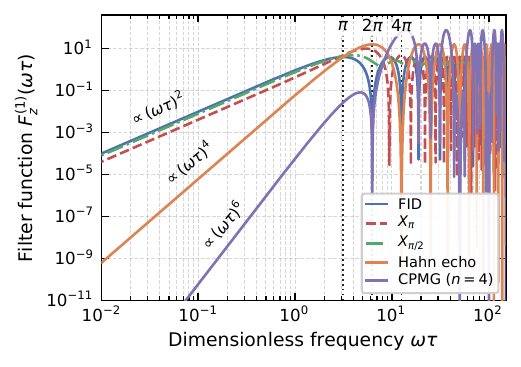}
    \caption{\label{fig:filter_functions}First-order longitudinal-noise filter functions $F_z^{(1)}(\omega\tau)$ for the five control protocols: free induction decay (FID), finite-duration $X_\pi$ and $X_{\pi/2}$ rotations, Hahn spin echo, and CPMG ($n = 4$ pulses). All protocols suppress low-frequency noise ($\omega\tau \ll 1$) with characteristic power-law scalings of $(\omega\tau)^2$, $(\omega\tau)^4$, and $(\omega\tau)^6$. Vertical dotted lines indicate the primary resonance peaks at $\omega\tau = \pi$, $2\pi$, and $4\pi$.}
\end{figure}

Figure~\ref{fig:filter_functions} shows the general high-pass filtering behavior shared by all considered control protocols. In the low-frequency regime ($\omega\tau \ll 1$), the filter functions scale as $(\omega\tau)^2$ for FID and single-pulse gates, and more steeply as $(\omega\tau)^4$ for Hahn spin echo and CPMG sequences with an odd number of pulses and as $(\omega\tau)^6$ for CPMG sequences with an even number of pulses. At intermediate frequencies ($\omega\tau \sim \pi\text{--}4\pi$, or up to $n\pi$ for an $n$-pulse CPMG sequence), each filter reaches a primary resonance peak where the noise period matches the characteristic timescale of the control protocol \cite{Barsotti2026, Dijk2019}. At higher frequencies ($\omega\tau \gg 1$), all five filter functions cease to grow and settle into bounded or damped oscillations around a constant nonzero asymptotic level.

The phase noise of the oscillator acts on the qubit in the same way as environmental dephasing noise. This equivalence follows from the fact that the oscillator phase defines the orientation of the rotating frame in which the qubit is controlled \cite{Ball2016, Huang2025}. A phase fluctuation $\delta\phi(t)$ appearing in Eq.~\eqref{eq:oscillator-signal} shifts the instantaneous drive frequency by 
$\delta\dot{\phi}(t)$, which in the rotating frame is equivalent to a noise term $\delta h_z(t)=-\frac{1}{2} \delta\dot{\phi}(t)$. Thus, the phase fluctuation of the oscillator is directly converted into a fluctuation of the longitudinal field experienced by the qubit.
Quantitatively, the single-sided phase-noise PSD of the oscillator $S_\phi^{(1)}(\omega)$ is related to the dephasing noise PSD $S_z^{(1)}(\omega)$ by
\begin{equation}
S_z^{(1)}(\omega) = \frac{1}{4}\omega^2 S_\phi^{(1)}(\omega),
\label{eq:Sz-Sphi}
\end{equation}
where the factor $\omega^2$ arises because frequency fluctuations are the time derivative of phase fluctuations, and the factor $1/4$ stems from the $1/2$ prefactor in $\delta h_z(t) = -\frac{1}{2}\delta\dot{\phi}(t)$ \cite{Ball2016, Dijk2019}.
 
Substituting Eqs.~\eqref{eq:Sz-Sphi}, \eqref{eq:chi}, and~\eqref{eq:SSB} into Eq.~\eqref{eq:fidelity} cancels the $\omega^2$ factor in the denominator \cite{Barsotti2026}. In the low-error regime ($\chi(\tau) \ll 1$), expanding the exponential yields a direct expression for the process infidelity:
\begin{equation}
    1-\mathcal{F}(\tau) \approx \frac{1}{2} \int_0^{\infty} 10^{\mathcal{L}(f)/10} F_z^{(1)}(2\pi f \tau)\,\mathrm{d}f.
    \label{eq:fidelity-f}
\end{equation}

\begin{figure}[h]
    \centering
    \includegraphics[width=\columnwidth]{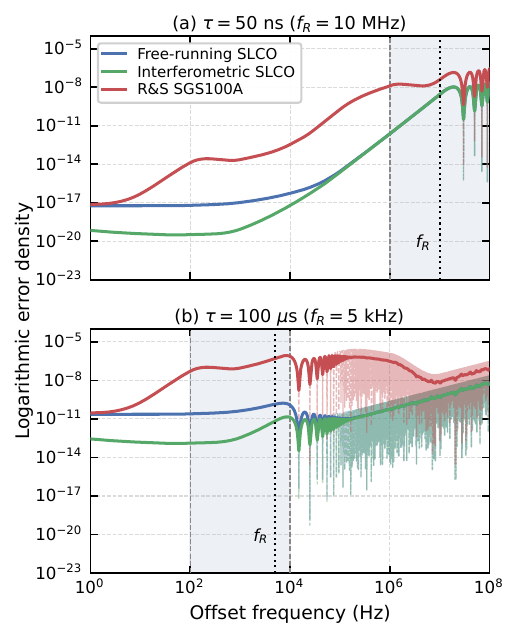}
    \caption{\label{fig:integrand_contribution}Logarithmic error density $f\ln(10)\,g(f,\tau)$ for a finite $X_{\pi}$ gate at two operation durations $\tau$: (a) a fast gate ($\tau = 50~\mathrm{ns}$) and (b) a slower microwave gate ($\tau = 100~\mu\mathrm{s}$). Thin dashed lines show the exact oscillatory integrands, while thick solid lines represent the cycle-averaged envelopes above the Rabi resonance frequency $f_R = \Omega/(2\pi) = 1/(2\tau)$ (vertical dotted lines). Shaded bands highlight the dominant error-contributing spectral regions: $1\text{--}100~\mathrm{MHz}$ for all sources in (a), and $100~\mathrm{Hz}\text{--}10~\mathrm{kHz}$ for the commercial synthesizer in (b) (whereas both SLCO configurations remain governed by their high-frequency white-noise floor).}
\end{figure}

To identify which spectral regions govern the gate infidelity, Fig.~\ref{fig:integrand_contribution} plots the logarithmic error density $f\ln(10)\,g(f,\tau)$, where $g(f,\tau) = \frac{1}{2} 10^{\mathcal{L}(f)/10} F_z^{(1)}(2\pi f\tau)$ is the integrand of Eq.~\eqref{eq:fidelity-f}, for a finite $X_\pi$ gate at two distinct timescales. Because plotting against $\log_{10} f$ transforms the integration measure as $\mathrm{d}f = f\ln(10)\,\mathrm{d}(\log_{10} f)$, the integral over each logarithmic interval directly reflects its fractional contribution to the total infidelity. For a fast gate duration $\tau = 50~\mathrm{ns}$ [Fig.~\ref{fig:integrand_contribution}(a)], relevant to superconducting transmons and semiconductor spin qubits, low-offset frequencies close to the carrier ($f \ll f_R$) are strongly suppressed. Consequently, the error integral is governed by noise components near the Rabi frequency $f_R = \Omega/(2\pi) = 1/(2\tau) = 10~\mathrm{MHz}$ and the adjacent white phase-noise floor ($f \gtrsim 1~\mathrm{MHz}$). Conversely, for a slower microwave gate $\tau = 100~\mu\mathrm{s}$ [Fig.~\ref{fig:integrand_contribution}(b)], typical of laser-free hyperfine control in trapped ions and neutral atoms, the Rabi resonance shifts more than three orders of magnitude down to $f_R = 5~\mathrm{kHz}$, where close-to-carrier oscillator noise is significantly elevated (Fig.~\ref{fig:phase_noise_comparison}). In this regime, close-to-carrier spectral components ($100~\mathrm{Hz}\text{--}10~\mathrm{kHz}$) grow substantially in weight and become the dominant source of infidelity for the commercial synthesizer, whereas for both SLCO configurations the suppressed near-carrier noise keeps this low-frequency peak well below the high-frequency white-noise floor until even longer operation times ($\tau \gtrsim 1~\mathrm{ms}$).

These results directly corroborate the findings of Barsotti \textit{et al.} \cite{Barsotti2026}: because the $\omega ^{2}$ conversion factor between phase and frequency noise cancels against the $\omega ^{-2}$ kernel in Eq.~\eqref{eq:chi}, far-from-carrier noise ($f \gg f_R$) does not inherently dominate gate errors, contrary to the earlier interpretation \cite{Ball2016}. Instead, the spectral interval contributing most strongly to gate infidelity depends on the pulse duration $\tau$. Comparing the oscillator phase-noise spectra (Fig.~\ref{fig:phase_noise_comparison}) with the filter functions (Fig.~\ref{fig:filter_functions}) clarifies this trade-off: although every control protocol acts as a high-pass filter that attenuates low-offset frequencies where $\mathcal{L}(f)$ is highest, increasing $\tau$ shifts the Rabi frequency $f_R = 1/(2\tau)$ toward lower frequencies. For the commercial synthesizer, this shift directly allows elevated close-to-carrier noise to enter the filter passband and govern the total infidelity. By contrast, because the SLCO sharply suppresses close-to-carrier noise, its gate error remains dominated primarily by the broadband white phase-noise floor across nanosecond and microsecond timescales, with low-frequency flicker noise becoming relevant only at millisecond durations. Consequently, achieving low gate errors across diverse qubit platforms requires suppressing both the broadband white-noise floor and the close-to-carrier flicker noise. The room-temperature SLCO meets both requirements, maintaining an ultralow PSD across the entire offset range and, under interferometric stabilization, suppressing the close-to-carrier $1/f^3$ noise critical for millisecond-scale operations.

\section{Gate infidelity across qubit timescales}

To compare the performance of microwave sources, we evaluate the process infidelity $1 - \mathcal{F}(\tau)$ via Eq.~\eqref{eq:fidelity-f} for three oscillators: the SLCO in a conventional free-running loop, the interferometrically stabilized SLCO, and a commercial synthesizer. The calculations use the measured phase-noise PSD of each source together with the five filter functions summarized in Table~\ref{tab:filter_functions}. The integration range $[0,\infty)$ is truncated to $[f_{\mathrm{min}}, f_{\mathrm{max}}]$. The lower limit $f_{\mathrm{min}} = 1~\text{Hz}$ corresponds to the inverse of a typical recalibration cycle, below which frequency drifts act as quasi-static offsets rather than stochastic dephasing \cite{Dijk2019}. The upper limit $f_{\mathrm{max}} = 100~\text{MHz}$ matches the upper bound of our phase-noise measurements and reflects the finite bandwidth of the qubit control line. For ultrashort pulses ($\tau \lesssim 100~\text{ns}$), truncating the white-noise floor at $100~\text{MHz}$ yields a lower bound on the total infidelity if the physical control bandwidth extends to higher frequencies \cite{Ball2016}. Note also that these infidelities are evaluated directly from the 10 GHz master-clock spectra and therefore represent the fundamental performance floor set by the reference oscillator itself; in a complete control chain, frequency division, mixing, or upconversion to specific qubit transition bands will contribute additional residual phase noise depending on the synthesis architecture.

\begin{figure}[h]
    \centering
    \includegraphics[width=\columnwidth]{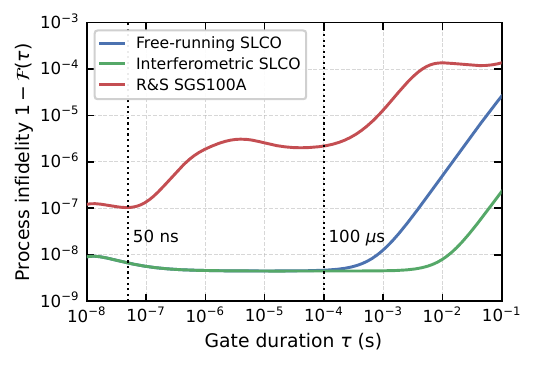}
    \caption{\label{fig:infidelity}Calculated process infidelity $1 - \mathcal{F}(\tau)$ for a finite $X_{\pi}$ gate as a function of gate duration $\tau$, integrated over $[1\text{ Hz}, 100\text{ MHz}]$ from the measured phase-noise spectra of three microwave sources. The vertical dotted lines indicate characteristic superconducting ($\tau = 50\text{ ns}$) and atomic ($\tau = 100\ \mu\text{s}$) gate durations.}
\end{figure}

Figure~\ref{fig:infidelity} shows the resulting process infidelity $1 - \mathcal{F}(\tau)$ for a finite $X_{\pi }$ gate across operation durations $\tau$ from $10~\text{ns}$ to $0.1~\text{s}$. For $\tau \lesssim 100~\mu\text{s}$, both SLCO configurations remain pinned at a white-noise-limited floor of $\approx 4.4 \times 10^{-9}$, set by the $-163~\text{dBc/Hz}$ phase-noise floor. This reduces single-gate infidelity by up to three orders of magnitude compared to the commercial synthesizer. Although single-gate infidelities at the $10^{-9}$ level lie well below the experimental resolution of current hardware, suppressing phase noise to this regime is essential for scaling: in multi-qubit processors driven by a shared master clock, oscillator phase fluctuations induce spatially correlated dephasing that accumulates across deep circuits and must remain orders of magnitude below fault-tolerant error-correction thresholds ($10^{-4}\text{--}10^{-3}$) \cite{Ball2016,Fowler2012,Krinner2019}. 

Whereas the commercial synthesizer reaches the $10^{-4}$ threshold within $\tau \approx 4.6~\mathrm{ms}$ due to its broad PLL noise pedestal, the free-running SLCO stays below this limit across the entire plotted range, reaching $2.6 \times 10^{-5}$ at $\tau = 0.1~\mathrm{s}$. With the interferometrically stabilized SLCO suppresses close-to-carrier $1/f^3$ fluctuations by two additional orders of magnitude, keeping the infidelity down to $2.3 \times 10^{-7}$ at $\tau = 0.1~\mathrm{s}$. Consequently, the SLCO eliminates oscillator phase noise from the qubit error budget across the full operational range of superconducting, spin, and atomic gate sequences.

Table~\ref{tab:infidelities} summarizes the calculated infidelities for all five control protocols at three representative durations: $\tau = 50~\text{ns}$ (superconducting and spin gates), $\tau = 100~\mu\text{s}$ (microwave-driven trapped-ion and neutral-atom gates), and $\tau = 10~\text{ms}$ (long coherence benchmarks and deep sequences). At $\tau = 50~\text{ns}$ and $100~\mu\text{s}$, both SLCO configurations remain dominated by the broadband white-noise floor across all protocols, yielding infidelities on the order of $10^{-9}\text{--}10^{-8}$ --- two to three orders of magnitude lower than those of the commercial synthesizer. Note that for white phase noise, multi-pulse sequences (SE and CPMG--4) accumulate slightly higher error than single rotations because the repeated $\pi$-pulses increase the asymptotic high-frequency filter weight. At $\tau = 10~\text{ms}$, where close-to-carrier flicker noise enters the passband, interferometric stabilization reduces the infidelity by roughly two orders of magnitude relative to the free-running SLCO (e.g., from $5.0 \times 10^{-7}$ to $8.0 \times 10^{-9}$ for $X_{\pi}$, and from $9.2 \times 10^{-7}$ to $1.1 \times 10^{-8}$ for FID), while dynamical decoupling provides further suppression of low-frequency drift.

\begin{table}[h]
\caption{Calculated process infidelities $1 - \mathcal{F}(\tau)$ for the five control protocols across three characteristic operation durations $\tau$.}
\label{tab:infidelities}
\begin{ruledtabular}
\renewcommand{\arraystretch}{1.5}
\begin{tabular}{llccc}
$\tau$ & Protocol & Free SLCO & Interf. SLCO & R\&S SGS100A \\
\hline
\multirow{5}{*}{$50~\mathrm{ns}$} 
  & FID           & $4.4 \times 10^{-9}$ & $4.4 \times 10^{-9}$ & $9.3 \times 10^{-8}$ \\
  & $X_{\pi}$     & $6.6 \times 10^{-9}$ & $6.6 \times 10^{-9}$ & $1.0 \times 10^{-7}$ \\
  & $X_{\pi/2}$   & $5.0 \times 10^{-9}$ & $5.0 \times 10^{-9}$ & $9.5 \times 10^{-8}$ \\
  & SE            & $1.3 \times 10^{-8}$ & $1.3 \times 10^{-8}$ & $1.8 \times 10^{-7}$ \\
  & CPMG--4       & $4.0 \times 10^{-8}$ & $4.0 \times 10^{-8}$ & $5.3 \times 10^{-7}$ \\
\hline
\multirow{5}{*}{$100~\mu\mathrm{s}$} 
  & FID           & $4.7 \times 10^{-9}$ & $4.4 \times 10^{-9}$ & $2.2 \times 10^{-6}$ \\
  & $X_{\pi}$     & $4.6 \times 10^{-9}$ & $4.4 \times 10^{-9}$ & $2.2 \times 10^{-6}$ \\
  & $X_{\pi/2}$   & $4.7 \times 10^{-9}$ & $4.4 \times 10^{-9}$ & $2.2 \times 10^{-6}$ \\
  & SE            & $1.3 \times 10^{-8}$ & $1.3 \times 10^{-8}$ & $5.4 \times 10^{-6}$ \\
  & CPMG--4       & $4.0 \times 10^{-8}$ & $4.0 \times 10^{-8}$ & $1.5 \times 10^{-5}$ \\
\hline
\multirow{5}{*}{$10~\mathrm{ms}$} 
  & FID           & $9.2 \times 10^{-7}$ & $1.1 \times 10^{-8}$ & $7.2 \times 10^{-5}$ \\
  & $X_{\pi}$     & $5.0 \times 10^{-7}$ & $8.0 \times 10^{-9}$ & $1.4 \times 10^{-4}$ \\
  & $X_{\pi/2}$   & $7.9 \times 10^{-7}$ & $1.0 \times 10^{-8}$ & $9.0 \times 10^{-5}$ \\
  & SE            & $1.9 \times 10^{-7}$ & $1.4 \times 10^{-8}$ & $2.0 \times 10^{-4}$ \\
  & CPMG--4       & $1.0 \times 10^{-7}$ & $4.0 \times 10^{-8}$ & $2.4 \times 10^{-4}$ \\
\end{tabular}
\end{ruledtabular}
\end{table}

\section{Conclusions}

We have evaluated master-clock-induced gate infidelities across microwave-controlled qubit platforms by combining the first-order filter-function formalism with $10~\mathrm{GHz}$ phase-noise spectra. Our calculations show that the spectral region governing gate error is determined by the Rabi frequency $f_R$ rather than by far-from-carrier noise. For fast nanosecond gates ($f_R \sim 10~\mathrm{MHz}$) typical of superconducting and spin qubits, low-offset noise is filtered out, and errors are set by the broadband white phase-noise floor. In this regime, a free-running room-temperature sapphire-loaded cavity oscillator (SLCO) reaches a $-163~\mathrm{dBc/Hz}$ floor and keeps infidelities at the $10^{-9}\text{--}10^{-8}$ level. As gate durations extend into the microsecond and millisecond regimes, $f_R$ shifts toward lower offsets, allowing close-to-carrier $1/f^3$ noise and phase-locked-loop pedestals in commercial synthesizers to enter the filter passband. Under interferometric stabilization, the SLCO suppresses this close-to-carrier flicker noise by more than $20~\mathrm{dB}$, reducing gate errors by two to four orders of magnitude overall and keeping them within $10^{-9}\text{--}10^{-7}$ up to $100~\mathrm{ms}$ atomic sequences.

Direct generation of a clean $10~\mathrm{GHz}$ signal at room temperature enables phase-coherent synthesis across the $1\text{--}20~\mathrm{GHz}$ qubit control band without the $20\log_{10}N$ multiplication penalty of megahertz quartz references. In scalable quantum processors, where a primary frequency reference synchronizes numerous classical electronic controllers, using an SLCO directly reduces the noise added by the control hardware. Lowering reference phase noise across both the close-to-carrier and broadband regimes keeps oscillator-induced errors well below fault-tolerant thresholds across deep quantum circuits without cryogenic oscillator infrastructure.

\begin{acknowledgments}
This work was carried out within the framework of the Development Program of the World-Class
Scientific Center “Center for Advanced Microelectronics” under Agreement No. 075-15-2025-608 between
the Ministry of Science and Higher Education of the Russian Federation and the Moscow Institute of Physics
and Technology.
\end{acknowledgments}

\section*{Data Availability}
The data that support the findings of this article (including the measured phase-noise spectra and numerical calculation scripts) are available from the corresponding author upon reasonable request.

\nocite{*} 
\bibliography{fidelity}

\end{document}